\pdfoutput=1
\documentclass[acmsmall,nonacm,9pt]{acmart}

\setcopyright{none}
\acmJournal{PACMPL}
\acmYear{2026}
\renewcommand\footnotetextauthorsaddresses[1]{}

\usepackage{mathpartir}
\usepackage{listings}
\usepackage{wrapfig}
\newenvironment{example}
  {\par\smallskip\pushQED{\qed}%
   \noindent\textsc{Example.}\ \itshape\ignorespaces}
  {\popQED\par\smallskip}
\newcommand{\kwf}[1]{\textup{\texttt{\color{black!65!blue}#1}}}  
\newcommand{\ttf}[1]{\textup{\texttt{#1}}}                                
\newcommand{\plpair}[2]{\ensuremath{\ttf{(}#1\ttf{,}\,#2\ttf{)}}}
\newcommand{\plfst}[1]{\ensuremath{\kwf{fst}\ #1}}
\newcommand{\plsnd}[1]{\ensuremath{\kwf{snd}\ #1}}
\newcommand{\plapp}[2]{\ensuremath{#1\ttf{(}#2\ttf{)}}}
\newcommand{\plreturn}[1]{\ensuremath{\kwf{return}\ttf{(}#1\ttf{)}}}
\newcommand{\plsample}[1]{\ensuremath{\kwf{sample}\ttf{(}#1\ttf{)}}}
\newcommand{\plscore}[1]{\ensuremath{\kwf{score}\ttf{(}#1\ttf{)}}}
\newcommand{\plnormalize}[1]{\ensuremath{\kwf{normalize}\ttf{(}#1\ttf{)}}}
\newcommand{\plletin}[3]{\ensuremath{\kwf{let}\ #1\ \ttf{=}\ #2\ \kwf{in}\ #3}}
\newcommand{\pleq}[2]{\ensuremath{#1\ \ttf{=}\ #2}}
\newcommand{\pland}[2]{\ensuremath{#1\ \kwf{and}\ #2}}
\newcommand{\plletrec}[2]{\ensuremath{\kwf{let}\ \kwf{rec}\ #1\ \kwf{in}\ #2}}
\newcommand{\plite}[3]{\ensuremath{\kwf{if}\ #1\ \kwf{then}\ #2\ \kwf{else}\ #3}}
\newcommand{\pltunit}{\ensuremath{\kwf{unit}}}
\newcommand{\pltbool}{\ensuremath{\kwf{bool}}}
\newcommand{\pltnat}{\ensuremath{\kwf{nat}}}
\newcommand{\pltreal}{\ensuremath{\kwf{real}}}
\newcommand{\pltprod}[2]{\ensuremath{#1 \times #2}}
\newcommand{\pltdist}[1]{\ensuremath{\kwf{P}\ttf{(}#1\ttf{)}}}
\newcommand{\plsem}[1]{\ensuremath{\llbracket #1 \rrbracket}}

\newcommand{\plnormal}[2]{\ensuremath{\mathcal{N}(#1, #2)}}

\makeatletter
\def\@acmplainindent{0pt}
\def\@acmdefinitionindent{0pt}
\def\@proofindent{\noindent}
\makeatother
\AtBeginDocument{\counterwithout{theorem}{section}}
\theoremstyle{acmdefinition}

\lstdefinelanguage{rec}{
  morekeywords={let,rec,and,in,if,then,else,return,sample,score,observe,normalize},
  morecomment=[n]{(*}{*)},
  sensitive=true}
\begin{document}

\title{Mutual Recursion on Values in a First-Order Probabilistic Language}

\author{Guillaume Baudart}
\affiliation{\institution{Inria}\country{France}}
\author{Louis Mandel}
\affiliation{\institution{IBM}\country{USA}}
\author{Christine Tasson}
\affiliation{\institution{ISAE/Supaero}\country{France}}

\maketitle

\section{Motivation}
\label{sec:motivation}

\begin{wrapfigure}{r}{0.45\textwidth}
\vspace{-1em}
\begin{lstlisting}[xleftmargin=0pt]
normalize(
  let rec c = sample(bernoulli(0.5))
  and a = if c then sample(normal(0, 1))
          else sample(normal(b, 0.1))
  and b = if c then sample(normal(a + 2, 1))
          else sample(normal(0, 1))
  in observe(|a - b| < 1); return(c))
\end{lstlisting}
\end{wrapfigure}
In this paper we extend a first-order probabilistic language with mutually recursive definitions.
Our goal is to define the semantics of such a language with a \emph{call-by-value} evaluation strategy.

Consider the program on the right, modeling a simple game.
The players first toss a coin to decide which player will play first.
If Alice (\texttt{a}) wins, Bob (\texttt{b}) tries to move away from her.
If Bob wins, Alice tries to get as close as possible to Bob.
We then observe that the two players are close. 
What is the probability that Alice wins?

The program introduces three mutually recursive equations to define the variables \texttt{c}, \texttt{a}, and \texttt{b} with a cyclic dependency between \texttt{a} and \texttt{b}. These equations cannot be statically scheduled.

In a deterministic language, mutually recursive definitions can be interpreted with a fixpoint operator over a flat CPO where variables are either $\bot$ or set to a value~\cite{pouzet-cmcs98,ColacoMPP23}.
Multiple works define fixpoint operators in probabilistic lambda-calculi~\cite{JonesP89,EhrhardPT18,VakarKS19}.
The least element is the null measure, and the partial order is $\mu_1 \le \mu_2$ iff $\forall U. \mu_1(U) \leq \mu_2(U)$.
Unfortunately, the Kleene fixpoint iteration of a set of mutually recursive equations starting at zero is zero because every iteration is linear.
A naive alternative is to define a fixpoint on measures over environments mapping variables to $\bot$-values ($V_{\bot} = V + \{\bot\}$).
The least element is $ \delta_{[x \mapsto \bot]_{x \in X}}$ and the order is $\mu_1 \sqsubseteq \mu_2$ if there is a coupling of $\mu_1$ and $\mu_2$ concentrated on pairs of environments $(\eta_1, \eta_2)$ where $\eta_2$ extends $\eta_1$.
However this semantics recomputes every variable at each fixpoint iteration, breaking correlation.
In the game, when Alice moves first, Bob is undefined. At the next iteration, Bob moves away from Alice's previous position, but Alice also resamples a new position unrelated to Bob's move.
Recent work~\cite{BaudartMT25} reduces the problem to the deterministic case by externalizing the source of randomness. 
Expressions are interpreted as functions mapping random elements to a value and positive score, recursive definitions are solved deterministically,
and the measures are recovered by integration over all random traces.
But this solution requires statically computing the set of random seeds and steps outside the kernel semantics.

Here we propose a new recursion operator that naturally extends the kernel semantics of~\cite{Staton2017}. The key idea is that the fixpoint is computed under nested integrals and random variables are thus only sampled once.

\section{Semantics: a fixpoint under integrals}
\label{sec:semantics}

\begin{wrapfigure}{r}{0.45\textwidth}
\vspace{-1em}
\small\centering
$
\begin{array}{@{}r@{\;}c@{\;}l@{}}
t & ::= & \pltunit \mid \pltbool \mid \pltnat \mid \pltreal \mid \pltprod{t}{t}
  \mid \pltdist{t}\\[0.4em]
e & ::= & x \mid c \mid \plapp{f}{e} \mid \plpair{e}{e} \mid \plfst{e} \mid \plsnd{e}\\
  & \mid & \plreturn{e} \mid \plsample{e} \mid \plscore{e}\\
  & \mid & \plnormalize{e} \mid \plite{e}{e}{e}\\
  & \mid & \plletin{x}{e}{e} \mid \plletrec{E}{e}\\
E & ::= & \pleq{x}{e} \mid \pland{E}{E}
\end{array}$
\end{wrapfigure}

The syntax of the language is presented on the right.
The language is an ML-based language extended with the probabilistic constructs: \kwf{sample}, \kwf{score}, and \kwf{normalize}.\footnote{$\kwf{observe}(e)$ is syntactic sugar for $\plscore{\plite{e}{1}{0}}$, and $e_1;e_2$ for $\plletin{\_}{e_1}{e_2}$.}
We then add blocks of mutually recursive equations $E$.

The semantics is given in Figure~\ref{fig:semantics} as an extension of the s-finite kernel semantics introduced in~\cite{Staton2017}.
The semantics of an expression $e$ of type $t$ in a typing context $\Gamma$, ${\plsem{e} : \plsem{\Gamma} \rightsquigarrow \plsem{t}}$, is a kernel mapping an environment $\gamma \in \plsem{\Gamma}$ to a measure over values of type $t$.
The equations $E$ of a block denote a measure over environments.
Starting from $\eta = \gamma \setminus \mathit{vars}(E)$, each iteration of the fixpoint integrates over all possible values of the variables that can be defined, i.e., the variables $x$ whose equations $x = e$ only depend on variables defined in previous iterations: $\mathit{fv}(e) \subseteq \mathit{dom}(\eta)$.
Each variable is thus sampled only once, and the fixpoint stops when the environment cannot be extended further. 
In call-by-value, for the semantics of a block $\plletrec{E}{e}$ to be non-zero, all the variables of the block $E$ must be defined (hence the characteristic function $\mathbf{1}_{\mathit{vars}(E) \subseteq \mathit{dom}(\eta)}$).
A conditional equation $x = \plite{y}{e_1}{e_2}$ is lazy and only evaluates the branch selected by the guard.
Other conditionals are strict but can be lifted to their own equation if needed.

\begin{figure}
\footnotesize
\[
\begin{array}{@{}l@{\;}l@{}}
\plsem{\plletrec{E}{e}}_\gamma
  &= \displaystyle\int \mathit{fix}_{\gamma \setminus \mathit{vars}(E)}(E)(d\eta)\; \mathbf{1}_{\mathit{vars}(E) \subseteq \mathit{dom}(\eta)}\, \plsem{e}_\eta\\[2ex]
\mathit{fix}_{\eta}(E)
  &= \begin{cases}
       \delta_\eta & \text{if } \plsem{E}_\eta = \delta_{[\,]}\\
       \displaystyle\int \plsem{E}_\eta(d\eta')\; \mathit{fix}_{\eta + \eta'}(E)
         & \text{otherwise}
     \end{cases}\\[4ex]
\plsem{\pleq{x}{\plite{y}{e_1}{e_2}}}_\eta
  &= \begin{cases}
       \plsem{\pleq{x}{e_1}}_\eta & \text{if } \eta(y) = \mathit{true}\\
       \plsem{\pleq{x}{e_2}}_\eta & \text{if } \eta(y) = \mathit{false}
     \end{cases}\\[3ex]
\plsem{\pleq{x}{e}}_\eta
  &= \begin{cases}
       \displaystyle\int \plsem{e}_\eta(dv)\; \delta_{[x \mapsto v]}
         & \text{if } x \notin \mathit{dom}(\eta) \text{ and }
           \mathit{fv}(e) \subseteq \mathit{dom}(\eta)\\
       \delta_{[\,]} & \text{otherwise}
     \end{cases}\\[4ex]
\plsem{\pland{E_1}{E_2}}_\eta
  &= \plsem{E_1}_\eta \otimes \plsem{E_2}_\eta
\end{array}
\]
\vspace{-1.5em}
\caption{Semantics of recursive equations. Other constructs are defined by the semantics of~\cite{Staton2017}. The empty environment is $[\,]$, $\delta_{\eta}$ is the Dirac measure on $\eta$, $\eta + \eta'$ the union of disjoint environments, and $\otimes$ the product of measures over them.}
\vspace{-1em}
\label{fig:semantics}
\end{figure}

\begin{example}
Let $p = \plletrec{E}{k}$, with $k = \kwf{observe}(|a - b| < 1); \plreturn{c}$, be the body of the game example.
{\footnotesize
\[
\mathit{fix}_{[\,]}(E)
= \begin{aligned}[t]
  &\tfrac12 \int \plnormal{0}{1}(da) \int \plnormal{a + 2}{1}(db)\,
     \delta_{[c \mapsto \mathit{true}, a \mapsto a, b \mapsto b]}\\[-0.65em]
  &+ \tfrac12 \int \plnormal{0}{1}(db) \int \plnormal{b}{0.1}(da)\,
     \delta_{[c \mapsto \mathit{false}, a \mapsto a, b \mapsto b]}
  \end{aligned}
\]}

\noindent
With the substitutions $u = b - a - 2$ and $u = (a - b) / 0.1$ we get:
{\footnotesize
\[
\begin{aligned}
\plsem{p}_{[\,]}
  &= \tfrac12 \int \plnormal{0}{1}(da) \int \plnormal{a + 2}{1}(db)\;
     \mathbf{1}_{|a - b| < 1}\, \delta_{\mathit{true}}
   + \tfrac12 \int \plnormal{0}{1}(db) \int \plnormal{b}{0.1}(da)\;
     \mathbf{1}_{|a - b| < 1}\, \delta_{\mathit{false}}\\
  &= \tfrac12 \int \plnormal{0}{1}(da) \int_{-3}^{-1} \plnormal{0}{1}(du)\;
     \delta_{\mathit{true}}
   + \tfrac12 \int \plnormal{0}{1}(db) \int_{-10}^{10} \plnormal{0}{1}(du)\;
     \delta_{\mathit{false}}\\
  &= \tfrac12 \int_{-3}^{-1} \plnormal{0}{1}(du)\;
     \delta_{\mathit{true}}
   + \tfrac12 \int_{-10}^{10} \plnormal{0}{1}(du)\;
     \delta_{\mathit{false}} \approx\; 0.079\, \delta_{\mathit{true}} + 0.5\, \delta_{\mathit{false}}
\end{aligned}
\]}

\noindent
After renormalization by the evidence $Z \approx 0.579$ we get $\plsem{p}_{[\,]} / Z \approx 0.136\, \delta_{\mathit{true}} +
0.864\, \delta_{\mathit{false}}$.
\end{example}

\section{Formalization}
\label{sec:formalization}

We used Claude Opus 5.5 and rocq-mcp\footnote{\url{https://github.com/LLM4Rocq/rocq-mcp}} to formalize our semantics as a conservative extension of the existing formalization of the s-finite kernel semantics~\cite{cohenaffeld,SaitoA23,AffeldtCS25}.
We proved the derivation of the example above (up to numerical evaluation) and the following theorem. The code is available online~\cite{letrecdev} and details can be found in the appendix.

\begin{theorem}[Dynamic Scheduling]\label{thm:dynamic}
Let $\mathbf{b}$ be the guard variables of the conditional equations in $E$ and, for each value $\mathbf{v}$ of $\;\mathbf{b}$, $E^{\mathbf{v}}$ the reduction of $E$ where the conditional equations are replaced by the branches selected by $\mathbf{v}$.
If for every $\mathbf{v}$, the equations of $E^{\mathbf{v}}$ can be scheduled in an order $\sigma^{\mathbf{v}}$ where each equation only depends on the previous ones and guards come before their conditionals, then
\medskip
\begin{center}
$
\plsem{\plletrec{E}{k}}_\gamma
= \sum_{\mathbf{v}} \plsem{\kwf{let}\ \sigma^{\mathbf{v}}(E^{\mathbf{v}})\ \kwf{in}\ \kwf{observe}(\mathbf{b} = \mathbf{v}); k}_\gamma
$
\end{center}
\medskip
where $\kwf{let}\ \sigma(E)\ \kwf{in}\ k$ denotes $\plletin{x_{\sigma_1}}{e_{\sigma_1}}{\dots\ \plletin{x_{\sigma_n}}{e_{\sigma_n}}{k}}$.
\end{theorem}

\begin{proof}[Sketch]
The continuation only runs when all the variables, in particular the guards, are defined, so the measure is a sum over $\mathbf{v}$ of its restrictions to $\mathbf{b} = \mathbf{v}$.
For each $\mathbf{v}$, each iteration of the fixpoint integrates over the values of all the variables that can be defined.
By Fubini, the resulting product measure can be split into nested integrals in any order, which corresponds to the semantics of nested let/in definitions.
Since the equations can be scheduled, none is stuck, and the fixpoint integrates over all the variables.
By Fubini again we can then reorder the nested integrals across iterations to follow $\sigma^{\mathbf{v}}$.
\end{proof}

\begin{example}
In our game example the only guard is $c$. In $E^{\mathit{true}}$, $a = \plsample{\plnormal{0}{1}}$, we can schedule ${\sigma^{\mathit{true}} = c, a, b}$. Symmetrically, $\sigma^{\mathit{false}} = c, b, a$.
\end{example}

\begin{corollary}[Static Scheduling]\label{cor:static}
If the equations of $E$ can be scheduled in an order $\sigma$ where each equation only depends on the previous ones, then $\plsem{\plletrec{E}{k}}_\gamma = \plsem{\kwf{let}\ \sigma(E)\ \kwf{in}\ k}_\gamma$.
\end{corollary}

\begin{acks}
The authors thank Guillaume Geoffroy and Thomas Ehrhard for many insightful discussions.
This work was partially supported by the Inria D\'efi LLM4Code and the Renaissance Philanthropy project ``Leaning and Rocq'ing''.
GB also benefited from Anthropic's AI for Science program.
\end{acks}

\paragraph{Use of generative AI}
The Rocq formalization was developed with Claude Opus 5.5, connected to the Rocq prover through rocq-mcp, under the direction of the authors, who chose the semantics and the statements of the theorems.
The authors reviewed the definitions and statements against the paper, with the help of an independent AI-based audit.
Claude was also used to discuss design choices and for the text: the authors wrote the main text, for which Claude proposed revisions that the authors edited; Claude wrote the first version of the appendix, which the authors then revised over several iterations.
The authors take full responsibility for the content of the paper.
This statement was written by Claude at the authors' request.

\bibliographystyle{ACM-Reference-Format}
\bibliography{references}


\begin{thebibliography}{11}


\ifx \showCODEN    \undefined \def \showCODEN     #1{\unskip}     \fi
\ifx \showISBNx    \undefined \def \showISBNx     #1{\unskip}     \fi
\ifx \showISBNxiii \undefined \def \showISBNxiii  #1{\unskip}     \fi
\ifx \showISSN     \undefined \def \showISSN      #1{\unskip}     \fi
\ifx \showLCCN     \undefined \def \showLCCN      #1{\unskip}     \fi
\ifx \shownote     \undefined \def \shownote      #1{#1}          \fi
\ifx \showarticletitle \undefined \def \showarticletitle #1{#1}   \fi
\ifx \showURL      \undefined \def \showURL       {\relax}        \fi
\providecommand\bibfield[2]{#2}
\providecommand\bibinfo[2]{#2}
\providecommand\natexlab[1]{#1}
\providecommand\showeprint[2][]{arXiv:#2}

\bibitem[Affeldt et~al\mbox{.}(2023)]%
        {cohenaffeld}
\bibfield{author}{\bibinfo{person}{Reynald Affeldt}, \bibinfo{person}{Cyril
  Cohen}, {and} \bibinfo{person}{Ayumu Saito}.}
  \bibinfo{year}{2023}\natexlab{}.
\newblock \showarticletitle{Semantics of Probabilistic Programs using s-Finite
  Kernels in {Coq}}. In \bibinfo{booktitle}{\emph{Proceedings of the 12th {ACM}
  {SIGPLAN} International Conference on Certified Programs and Proofs, {CPP}
  2023}}. \bibinfo{publisher}{ACM}, \bibinfo{address}{New York, NY, USA},
  \bibinfo{pages}{3--16}.
\newblock
\href{https://doi.org/10.1145/3573105.3575691}{doi:\nolinkurl{10.1145/3573105.3575691}}


\bibitem[Affeldt et~al\mbox{.}(2025)]%
        {AffeldtCS25}
\bibfield{author}{\bibinfo{person}{Reynald Affeldt}, \bibinfo{person}{Cyril
  Cohen}, {and} \bibinfo{person}{Ayumu Saito}.}
  \bibinfo{year}{2025}\natexlab{}.
\newblock \showarticletitle{Semantics of Probabilistic Programs Using s-Finite
  Kernels in Dependent Type Theory}.
\newblock \bibinfo{journal}{\emph{ACM Trans. Probab. Mach. Learn.}}
  \bibinfo{volume}{1}, \bibinfo{number}{3} (\bibinfo{year}{2025}),
  \bibinfo{pages}{1--34}.
\newblock
\href{https://doi.org/10.1145/3732291}{doi:\nolinkurl{10.1145/3732291}}


\bibitem[Baudart et~al\mbox{.}(2025)]%
        {BaudartMT25}
\bibfield{author}{\bibinfo{person}{Guillaume Baudart}, \bibinfo{person}{Louis
  Mandel}, {and} \bibinfo{person}{Christine Tasson}.}
  \bibinfo{year}{2025}\natexlab{}.
\newblock \showarticletitle{Schedule Agnostic Semantics for Reactive
  Probabilistic Programming}.
\newblock \bibinfo{journal}{\emph{ACM Trans. Probab. Mach. Learn.}}
  \bibinfo{volume}{1}, \bibinfo{number}{3}, Article \bibinfo{articleno}{18}
  (\bibinfo{year}{2025}), \bibinfo{numpages}{43}~pages.
\newblock
\href{https://doi.org/10.1145/3737889}{doi:\nolinkurl{10.1145/3737889}}


\bibitem[Baudart et~al\mbox{.}(2026)]%
        {letrecdev}
\bibfield{author}{\bibinfo{person}{Guillaume Baudart}, \bibinfo{person}{Louis
  Mandel}, {and} \bibinfo{person}{Christine Tasson}.}
  \bibinfo{year}{2026}\natexlab{}.
\newblock \bibinfo{title}{Mutual Recursion on Values: {Rocq} Formalization}.
\newblock
\urldef\tempurl%
\url{https://github.com/gbdrt/analysis/tree/letrec}
\showURL{%
\tempurl}


\bibitem[Caspi and Pouzet(1998)]%
        {pouzet-cmcs98}
\bibfield{author}{\bibinfo{person}{Paul Caspi} {and} \bibinfo{person}{Marc
  Pouzet}.} \bibinfo{year}{1998}\natexlab{}.
\newblock \showarticletitle{A Co-iterative Characterization of Synchronous
  Stream Functions}.
\newblock \bibinfo{journal}{\emph{Electronic Notes in Theoretical Computer
  Science}}  \bibinfo{volume}{11} (\bibinfo{year}{1998}),
  \bibinfo{pages}{1--21}.
\newblock
\href{https://doi.org/10.1016/S1571-0661(04)00050-7}{doi:\nolinkurl{10.1016/S1571-0661(04)00050-7}}


\bibitem[Cola{\c{c}}o et~al\mbox{.}(2023)]%
        {ColacoMPP23}
\bibfield{author}{\bibinfo{person}{Jean{-}Louis Cola{\c{c}}o},
  \bibinfo{person}{Michael Mendler}, \bibinfo{person}{Baptiste Pauget}, {and}
  \bibinfo{person}{Marc Pouzet}.} \bibinfo{year}{2023}\natexlab{}.
\newblock \showarticletitle{A Constructive State-based Semantics and
  Interpreter for a Synchronous Data-flow Language with State Machines}.
\newblock \bibinfo{journal}{\emph{{ACM} Trans. Embed. Comput. Syst.}}
  \bibinfo{volume}{22}, \bibinfo{number}{5s} (\bibinfo{year}{2023}),
  \bibinfo{pages}{1--26}.
\newblock
\href{https://doi.org/10.1145/3609131}{doi:\nolinkurl{10.1145/3609131}}


\bibitem[Ehrhard et~al\mbox{.}(2018)]%
        {EhrhardPT18}
\bibfield{author}{\bibinfo{person}{Thomas Ehrhard}, \bibinfo{person}{Michele
  Pagani}, {and} \bibinfo{person}{Christine Tasson}.}
  \bibinfo{year}{2018}\natexlab{}.
\newblock \showarticletitle{Measurable Cones and Stable, Measurable Functions:
  a Model for Probabilistic Higher-Order Programming}.
\newblock \bibinfo{journal}{\emph{Proc. {ACM} Program. Lang.}}
  \bibinfo{volume}{2}, \bibinfo{number}{{POPL}} (\bibinfo{year}{2018}),
  \bibinfo{pages}{1--28}.
\newblock
\href{https://doi.org/10.1145/3158147}{doi:\nolinkurl{10.1145/3158147}}


\bibitem[Jones and Plotkin(1989)]%
        {JonesP89}
\bibfield{author}{\bibinfo{person}{C. Jones} {and} \bibinfo{person}{Gordon~D.
  Plotkin}.} \bibinfo{year}{1989}\natexlab{}.
\newblock \showarticletitle{A Probabilistic Powerdomain of Evaluations}. In
  \bibinfo{booktitle}{\emph{Proceedings of the Fourth Annual Symposium on Logic
  in Computer Science, {LICS} 1989}}. \bibinfo{publisher}{{IEEE} Computer
  Society}, \bibinfo{address}{Los Alamitos, CA, USA},
  \bibinfo{pages}{186--195}.
\newblock
\href{https://doi.org/10.1109/LICS.1989.39173}{doi:\nolinkurl{10.1109/LICS.1989.39173}}


\bibitem[Saito and Affeldt(2023)]%
        {SaitoA23}
\bibfield{author}{\bibinfo{person}{Ayumu Saito} {and} \bibinfo{person}{Reynald
  Affeldt}.} \bibinfo{year}{2023}\natexlab{}.
\newblock \showarticletitle{Experimenting with an Intrinsically-Typed
  Probabilistic Programming Language in {Coq}}. In
  \bibinfo{booktitle}{\emph{Programming Languages and Systems -- 21st Asian
  Symposium, {APLAS} 2023}} \emph{(\bibinfo{series}{Lecture Notes in Computer
  Science})}. \bibinfo{publisher}{Springer}, \bibinfo{pages}{182--202}.
\newblock
\href{https://doi.org/10.1007/978-981-99-8311-7_9}{doi:\nolinkurl{10.1007/978-981-99-8311-7_9}}


\bibitem[Staton(2017)]%
        {Staton2017}
\bibfield{author}{\bibinfo{person}{Sam Staton}.}
  \bibinfo{year}{2017}\natexlab{}.
\newblock \showarticletitle{Commutative Semantics for Probabilistic
  Programming}. In \bibinfo{booktitle}{\emph{Programming Languages and Systems,
  26th European Symposium on Programming, {ESOP} 2017}}
  \emph{(\bibinfo{series}{Lecture Notes in Computer Science},
  Vol.~\bibinfo{volume}{10201})}. \bibinfo{publisher}{Springer},
  \bibinfo{address}{Berlin, Heidelberg}, \bibinfo{pages}{855--879}.
\newblock
\href{https://doi.org/10.1007/978-3-662-54434-1_32}{doi:\nolinkurl{10.1007/978-3-662-54434-1_32}}


\bibitem[V{\'{a}}k{\'{a}}r et~al\mbox{.}(2019)]%
        {VakarKS19}
\bibfield{author}{\bibinfo{person}{Matthijs V{\'{a}}k{\'{a}}r},
  \bibinfo{person}{Ohad Kammar}, {and} \bibinfo{person}{Sam Staton}.}
  \bibinfo{year}{2019}\natexlab{}.
\newblock \showarticletitle{A Domain Theory for Statistical Probabilistic
  Programming}.
\newblock \bibinfo{journal}{\emph{Proc. {ACM} Program. Lang.}}
  \bibinfo{volume}{3}, \bibinfo{number}{{POPL}} (\bibinfo{year}{2019}),
  \bibinfo{pages}{1--29}.
\newblock
\href{https://doi.org/10.1145/3290349}{doi:\nolinkurl{10.1145/3290349}}


\end{thebibliography}

\clearpage

\appendix
\lstdefinelanguage{rocq}{
  morekeywords={Definition,Fixpoint,CoFixpoint,Lemma,Theorem,Corollary,
    Proposition,Fact,Remark,Example,Inductive,Record,Structure,Let,
    Variable,Variables,Hypothesis,Hypotheses,Context,Section,End,Module,
    Arguments,Implicit,Notation,Local,Global,Proof,Qed,Defined,
    match,with,end,return,as,if,then,else,is,fun,forall,exists,let,in},
  morecomment=[n]{(*}{*)},
  sensitive=true}
\catcode`\~=12
\lstdefinestyle{rocq}{language=rocq, basicstyle=\ttfamily,
  keywordstyle=\color{black!40!blue}, commentstyle=\color{black!60},
  columns=fullflexible, keepspaces=true, breaklines=false,
  literate={->}{{$\rightarrow$}}2 {=>}{{$\Rightarrow$}}2
           {~>}{{$\rightsquigarrow$}}2 {<-}{{$\leftarrow$}}2}
\catcode`\~=13
\newcommand{\rocqurl}[1]{\rocqrepo/\csname rocqpath@#1\endcsname\#L\csname rocqline@#1\endcsname}
\newcommand{\rocqat}[1]{\llap{\href{\rocqurl{#1}}{\raisebox{-0.19em}{\includegraphics[height=0.9em]{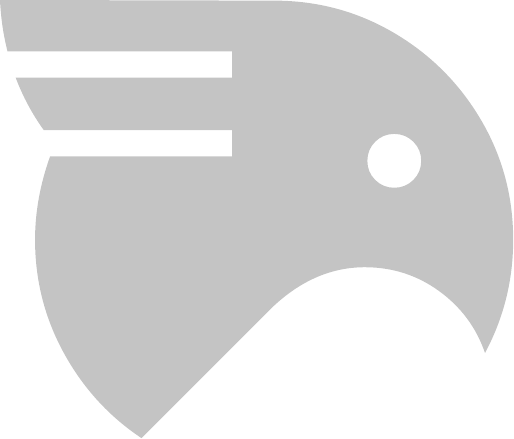}}}\hspace{\dimexpr\marginparsep+1em\relax}}}
\lstnewenvironment{rocq}{\endgraf\nopagebreak\noindent\minipage{\linewidth}\lstset{style=rocq, xleftmargin=1em, escapeinside={(*@}{@*)}}}{\endminipage\endgraf}
\lstnewenvironment{rocqnext}{\endgraf\noindent\minipage{\linewidth}\lstset{style=rocq, xleftmargin=1em, escapeinside={(*@}{@*)}}}{\endminipage\endgraf}
\newcommand{\rocqi}{\lstinline[style=rocq, basicstyle=\ttfamily]}
\makeatletter\@mparswitchfalse\makeatother\reversemarginpar 
\newcommand{\rocqrepo}{https://github.com/gbdrt/analysis/blob/letrec}
\newcommand{\rocqfile}[2]{\href{\rocqrepo/#1}{\texttt{#2}}}
\newcommand{\rocqsec}[2]{\href{\rocqurl{#1}}{\texttt{#2}}}
\newcommand{\rocqtarget}[3]{%
  \expandafter\def\csname rocqpath@#1\endcsname{#2}%
  \expandafter\def\csname rocqline@#1\endcsname{#3}}
\rocqtarget{kprecomp}{theories/prob_lang.v}{2014}
\rocqtarget{pval}{analysis_stdlib/lang_syntax.v}{994}
\rocqtarget{execP}{analysis_stdlib/lang_syntax.v}{2011}
\rocqtarget{pstate}{analysis_stdlib/lang_syntax.v}{1162}
\rocqtarget{ptrans}{analysis_stdlib/lang_syntax.v}{1166}
\rocqtarget{exp_letrec}{analysis_stdlib/lang_syntax.v}{667}
\rocqtarget{game_r}{analysis_stdlib/letrec_game.v}{180}
\rocqtarget{lifted}{analysis_stdlib/lang_syntax.v}{1158}
\rocqtarget{eqn}{analysis_stdlib/lang_syntax.v}{1295}
\rocqtarget{fv_defined}{analysis_stdlib/lang_syntax.v}{1341}
\rocqtarget{gsel}{analysis_stdlib/lang_syntax.v}{1373}
\rocqtarget{sel}{analysis_stdlib/lang_syntax.v}{1382}
\rocqtarget{branch}{analysis_stdlib/lang_syntax.v}{1385}
\rocqtarget{step}{analysis_stdlib/lang_syntax.v}{1390}
\rocqtarget{cready}{analysis_stdlib/lang_syntax.v}{1399}
\rocqtarget{execP_letrec}{analysis_stdlib/lang_syntax.v}{2229}
\rocqtarget{chain}{analysis_stdlib/letrec_semantics.v}{1218}
\rocqtarget{execP_letrec_sum}{analysis_stdlib/letrec_semantics.v}{1737}
\rocqtarget{execP_letrec_uniform}{analysis_stdlib/letrec_semantics.v}{1759}
\rocqtarget{game_e}{analysis_stdlib/letrec_game.v}{193}
\rocqtarget{execP_game}{analysis_stdlib/letrec_game.v}{217}
\rocqtarget{game_posterior}{analysis_stdlib/letrec_game.v}{412}
\rocqtarget{dflag}{analysis_stdlib/lang_syntax.v}{1198}
\rocqtarget{eqn_of}{analysis_stdlib/lang_syntax.v}{1302}
\rocqtarget{exec_eqn}{analysis_stdlib/lang_syntax.v}{2014}
\rocqtarget{ready}{analysis_stdlib/lang_syntax.v}{1362}
\rocqtarget{run}{analysis_stdlib/lang_syntax.v}{1387}
\rocqtarget{round}{analysis_stdlib/lang_syntax.v}{1393}
\rocqtarget{bottom}{analysis_stdlib/lang_syntax.v}{1396}
\rocqtarget{letrec_sem}{analysis_stdlib/lang_syntax.v}{1407}
\rocqtarget{F}{analysis_stdlib/letrec_semantics.v}{1216}
\rocqtarget{game_es}{analysis_stdlib/letrec_game.v}{184}
\rocqtarget{game}{analysis_stdlib/letrec_game.v}{199}
\rocqtarget{sec_letrec_semantics}{analysis_stdlib/lang_syntax.v}{1306}
\rocqtarget{sec_block}{analysis_stdlib/letrec_semantics.v}{1106}
\rocqtarget{sec_flat_cpo_theory}{analysis_stdlib/letrec_semantics.v}{159}

\newcommand{\rocqlink}[1]{\leavevmode\marginpar{\raggedleft\href{\rocqrepo/\csname rocqpath@#1\endcsname\#L\csname rocqline@#1\endcsname}{\raisebox{-0.19em}{\includegraphics[height=0.9em]{rocq-logo}}}}}

\raggedbottom 
\clubpenalties 3 10000 10000 0 \widowpenalties 3 10000 10000 0
\section{Formalization}
\label{app:formalization}

We build on the Rocq formalization of the s-finite kernel semantics of~\cite{Staton2017} in the MathComp-Analysis library (\href{https://github.com/math-comp/analysis/pull/912}{PR \#912 of \texttt{math-comp/analysis}}). In particular, we rely on the following definitions:
\begin{itemize}
\item s-finite kernels (file \rocqfile{theories/kernel.v}{kernel.v}) and the combinators of \rocqfile{theories/prob_lang.v}{prob\_lang.v} used to interpret programs (\texttt{ret}, \texttt{letin'}, \texttt{ite}, \texttt{fail'}, \texttt{normalize}, \dots), and Fubini's theorem for s-finite measures (\texttt{sfinite\_Fubini});
\item the syntax of the first-order language (contexts \texttt{ctx}, types \texttt{typ}, environments \texttt{mctx}) and its evaluation into kernels, \texttt{execD} for deterministic and \texttt{execP} for probabilistic expressions (file \rocqfile{analysis_stdlib/lang_syntax.v}{lang\_syntax.v}). The constructs \texttt{let}, \texttt{sample}, \texttt{score}, \texttt{if} and \texttt{normalize} already have the semantics of~\cite{Staton2017}.
\end{itemize}

Our extension~\cite{letrecdev} adds the following contributions:
\begin{itemize}
\item in \rocqfile{theories/prob_lang.v}{prob\_lang.v}, the precomposition of a kernel by a measurable function (\texttt{kprecomp});
\item in \rocqfile{analysis_stdlib/lang_syntax.v}{lang\_syntax.v}, the constructor of blocks, the free variables and readiness, partial environments, the semantics of blocks, and its evaluation rule (Sections~\ref{app:syntax}--\ref{app:block});
\item in the new file \rocqfile{analysis_stdlib/letrec_semantics.v}{letrec\_semantics.v}, the main theorems of Section~\ref{sec:formalization} (Section~\ref{app:theorems});
\item in the new file \rocqfile{analysis_stdlib/letrec_confluence.v}{letrec\_confluence.v}, the independence of the evaluation order of ready equations;
\item in the new file \rocqfile{analysis_stdlib/letrec_game.v}{letrec\_game.v}, the game example (Section~\ref{app:theorems}).
\end{itemize}
Click on the Rocq logos~\raisebox{-0.19em}{\includegraphics[height=0.9em]{rocq-logo}} in the margin to access the code online.

\subsection{Background: kernel semantics}
\label{app:background}

An expression \mbox{\texttt{e : exp P g t}} is a probabilistic (\texttt{P}) expression of type \texttt{t} in the typing context \texttt{g}, and denotes an s-finite kernel~\cite{Staton2017}
\begin{rocq}
(*@\rocqat{execP}@*)execP e : pval R g t
(*@\rocqat{pval}@*)pval R g t := R.-sfker mctx g ~> mtyp t
\end{rocq}
from the measurable space \mbox{\texttt{mctx g}} of environments ($\plsem{\Gamma}$) to the measurable space \mbox{\texttt{mtyp t}} of values of type \texttt{t} ($\plsem{t}$), i.e., $\plsem{e} : \plsem{\Gamma} \rightsquigarrow \plsem{t}$. Here, \rocqi|R.-sfker X ~> Y| is the type of s-finite kernels from \texttt{X} to \texttt{Y}, and \texttt{R} is a type of real numbers (\mbox{\texttt{R : realType}}) that parametrizes all the definitions. To define the semantics of blocks, we use five kernel combinators:
\begin{itemize}
\item the Dirac kernel \mbox{\texttt{ret f}}: $x \mapsto \delta_{f(x)}$;
\item the sequential composition \mbox{\texttt{letin' k1 k2}} (\kwf{let}/\kwf{in}): $x \mapsto \int k_1(x)(dy)\; k_2(y, x)$;
\item the conditional \mbox{\texttt{ite f k1 k2}}, for a measurable test $f$: $x \mapsto$ \texttt{if} $f(x)$ \texttt{then} $k_1(x)$ \texttt{else} $k_2(x)$;
\item the null kernel \texttt{fail'};
\item the precomposition \mbox{\texttt{kprecomp f k}} of a kernel by a measurable function, which we add to the library \cite[file \rocqfile{theories/prob_lang.v}{prob\_lang.v}]{letrecdev}: $x \mapsto k(f(x))$.\rocqlink{kprecomp}
\end{itemize}
In the code, \texttt{ret}, \texttt{ite} and \texttt{kprecomp} do not take the function $f$ itself but a proof that it is measurable, named \texttt{measurable\_f} by convention. For instance,
\begin{center}
\rocqi|ite (measurable_ready i) k1 k2| \quad reads \quad \rocqi|if ready i then k1 else k2|
\end{center}
Every definition below is built from these combinators, and is thus an s-finite kernel by construction.

\subsection{Syntax extension}
\label{app:syntax}

We add $\plletrec{E}{e}$ to the constructors of \texttt{exp} \cite[file \rocqfile{analysis_stdlib/lang_syntax.v}{lang\_syntax.v}]{letrecdev}, as \mbox{\texttt{exp\_letrec es e}}:
\begin{rocq}
(*@\rocqat{exp_letrec}@*)| exp_letrec g (r : ctx) t
    (es : forall n, exp P (r ++ g) (nth Unit (map snd r) n))
    (e : exp P (r ++ g) t) : exp P g t.
\end{rocq}
The variables of the block and their types form a context \texttt{r}, i.e., a list of pairs (name, type), and \mbox{\texttt{map snd r}} is the list of their types.
The equations are a family \texttt{es} indexed by the positions of \texttt{r}: equation \texttt{n} defines the \texttt{n}-th variable\footnote{\texttt{Unit} is the default value of \mbox{\texttt{nth Unit l n}} when \texttt{n} $\geq$ \mbox{\texttt{size l}}, which is never used.} and is typed in \mbox{\texttt{r ++ g}} (the ambient context \texttt{g} extended with the block variables \texttt{r}).
The continuation \texttt{e} is typed in the same context.
The notation \texttt{rec\_eqs} \cite[file \rocqfile{analysis_stdlib/letrec_game.v}{letrec\_game.v}]{letrecdev} gives the syntax of the paper.

\begin{example}
  The game example can be written as follows \cite[file \rocqfile{analysis_stdlib/letrec_game.v}{letrec\_game.v}]{letrecdev}:
\begin{rocq}
(*@\rocqat{game_r}@*)Definition game_r : ctx := [:: ("c", Bool); ("a", Real); ("b", Real)].
\end{rocq}
\begin{rocqnext}
(*@\rocqat{game_es}@*)Definition game_es :
    forall n, @exp R P (game_r ++ [::])%SEQ (nth Unit (map snd game_r) n) :=
  [rec_eqs "c" := Sample Bernoulli {1 / 2}:R
   and "a" := if #{"c"} then Sample Normal {0}:R {1} {oner_neq0 R}
              else Sample Normal #{"b"} {1 / 10 : R} {tenth_neq0}
   and "b" := if #{"c"} then Sample Normal (#{"a"} + {2}:R) {1} {oner_neq0 R}
              else Sample Normal {0}:R {1} {oner_neq0 R}].
\end{rocqnext}
where \texttt{\#\{"b"\}} is the notation used to read variable \texttt{b}.
The capitalized \texttt{Unit}, \texttt{Bool} and \texttt{Real} are types of the language (constructors of \texttt{typ}), interpreted by \texttt{mtyp} as the Rocq types \texttt{unit}, \texttt{bool} and~\texttt{R}.
Since variable names are strings, the scope of strings is open, and \texttt{\%SEQ} selects the concatenation of lists for \texttt{++} instead of the concatenation of strings.
\end{example}

\subsection{Partial environments}
\label{app:env}

The fixpoint of Figure~\ref{fig:semantics} manipulates measures over environments $\eta$, whose domain grows at each iteration from $\gamma \setminus \mathit{vars}(E)$.
In Rocq, we separate $\eta = (\gamma \setminus \mathit{vars}(E)) + \rho$ into the ambient environment $\gamma$ and a partial environment $\rho$ over the block variables, so that $x_i \in \mathit{dom}(\eta)$ if and only if $x_i \in \mathit{dom}(\rho)$.
We represent $\rho$ \cite[file \rocqfile{analysis_stdlib/lang_syntax.v}{lang\_syntax.v}]{letrecdev} by pairing the value $v$ of each variable with a boolean flag $(v \neq \bot)$, i.e., $V_\bot$ (Section~\ref{sec:motivation}) is encoded as $\mathbb{B} \times V$. When the flag is \texttt{false}, the value is a placeholder.
\begin{rocq}
(*@\rocqat{lifted}@*)Definition lifted (r : ctx) : ctx := [seq (p.1, Pair Bool p.2) | p <- r].
\end{rocq}
\begin{rocqnext}
(*@\rocqat{dflag}@*)Definition dflag r i (rho : @mctx R (lifted r)) : bool :=
  isdef (acc_typ (map snd (lifted r)) i rho).
\end{rocqnext}
The context \mbox{\texttt{lifted r}} replaces the type \texttt{t} of each variable of \texttt{r} by \mbox{\texttt{Pair Bool t}}, the type of the pairs (flag, value).
Here \texttt{acc\_typ}~\cite{SaitoA23} returns the \texttt{i}-th component of \texttt{rho}, a pair (flag, value), and \texttt{isdef} returns its flag (\texttt{false} past the end of \texttt{r}).\footnote{\mbox{\texttt{@mctx R g}} is \mbox{\texttt{mctx g}} with the implicit argument \texttt{R} made explicit.} We have the following correspondence:
\begin{center}
  \small
\begin{tabular}{@{}lll@{}}
\toprule
Paper & Rocq & Description\\
\midrule
$\gamma$ & \texttt{s : mctx g} & ambient environment\\
$\rho$ & \texttt{rho : mctx (lifted r)} & partial environment of the block\\
$x_i \in \mathit{dom}(\rho)$ & \texttt{dflag r i rho} & the flag of $x_i$ (is $x_i$ defined in $\rho$)\\
$[\,]$ & \texttt{point} & all flags are \texttt{false}\\
$\rho + [x_i \mapsto v]$ & \texttt{updl r i v rho} & sets the flag and the value of $x_i$\\
$\eta$ & \texttt{env (rho, s)} & drops the flags, adds the ambient \texttt{s}\\
\bottomrule
\end{tabular}
\end{center}
\noindent
We also define the type \mbox{\texttt{pt := mctx (lifted r) * mctx g}} of the pairs \mbox{\texttt{(rho, s)}} of a partial environment and an ambient environment.
In the following, \mbox{\texttt{p : pt}} denotes such a pair, with \mbox{\texttt{rho = p.1}} and \mbox{\texttt{s = p.2}}.

\subsection{Equations}
\label{app:ready}

An equation is a record \cite[file \rocqfile{analysis_stdlib/lang_syntax.v}{lang\_syntax.v}]{letrecdev} with an optional guard and, for each value of the guard, the kernel and the free variables of the corresponding branch.
A conditional equation $x = \plite{y}{e_1}{e_2}$ has the guard \mbox{\texttt{Some y}} and the branches $e_1$ (\texttt{true}) and $e_2$ (\texttt{false}).
Any other equation $x = e$ has no guard, and both of its branches are $e$.
\begin{rocq}
(*@\rocqat{eqn}@*)Record eqn (R : realType) (g : ctx) (t : typ) := Eqn {
  eqn_guard : option string ;
  eqn_ker : bool -> pval R g t ;
  eqn_fv : bool -> seq string }.
\end{rocq}
\begin{rocqnext}
(*@\rocqat{eqn_of}@*)Definition eqn_of g t (e : exp P g t) (ks : bool -> pval R g t) : eqn R g t :=
  Eqn (body_guard e) ks (fun b => free_vars (body_branch e b)).
\end{rocqnext}
\begin{rocqnext}
(*@\rocqat{exec_eqn}@*)Definition exec_eqn g t (e : exp P g t) : eqn R g t :=
  eqn_of e (fun b => execP (body_branch e b)).
\end{rocqnext}
For an equation $x = e$, \mbox{\texttt{exec\_eqn e}} builds the record with \texttt{eqn\_of}: \mbox{\texttt{body\_guard e}} computes the guard, \mbox{\texttt{body\_branch e b}} selects the branch \texttt{b}, whose free variables are computed by \texttt{free\_vars} and whose kernel is given by \texttt{execP}.

The semantics of a block is defined in the Rocq section \rocqsec{sec_letrec_semantics}{letrec\_semantics} \cite[file \rocqfile{analysis_stdlib/lang_syntax.v}{lang\_syntax.v}]{letrecdev}, which declares the following variables: the ambient context \texttt{g}, the context \texttt{r} of the block variables (Section~\ref{app:syntax}), the equations \texttt{eqs}, where \mbox{\texttt{eqs i : eqn R (r ++ g) (nth Unit (map snd r) i)}} is the equation of the \texttt{i}-th variable, and the kernel \texttt{ke} of the continuation.
Following Figure~\ref{fig:semantics}, equation \texttt{i} is \emph{ready} for \mbox{\texttt{p : pt}} when $x_i$ is still undefined but the guard and the free variables of the selected branch are all defined:
\begin{rocq}
(*@\rocqat{fv_defined}@*)Definition fv_defined i (p : pt) : bool :=
  if eqn_guard (eqs i) is Some c then
    defined r c p.1 &&
    all (defined r ^~ p.1) (eqn_fv (eqs i) (bval (r ++ g) c (env p)))
  else all (defined r ^~ p.1) (eqn_fv (eqs i) true).
\end{rocq}
\begin{rocqnext}
(*@\rocqat{ready}@*)Definition ready i (p : pt) : bool := ~~ dflag r i p.1 && fv_defined i p.
\end{rocqnext}
Here, \mbox{\texttt{defined r x rho}} tests if the variable named \texttt{x} is defined, \mbox{\texttt{bval (r ++ g) c (env p)}} is the value of the guard \texttt{c}, \rocqi|defined r ^~ p.1| is the function \rocqi|fun x => defined r x p.1|, and \rocqi|~~| is the boolean negation.
Readiness is a measurable test (lemma \texttt{measurable\_ready}).
If the guard is undefined, \texttt{fv\_defined} is \texttt{false} and the equation is not ready. In Figure~\ref{fig:semantics}, the conditional rule does not apply, and the general rule requires $\mathit{fv}(\plite{y}{e_1}{e_2}) \subseteq \mathit{dom}(\eta)$, which fails since $y$ is undefined.
The scheduling is dynamic: the same equation can be ready when the guard \texttt{c} is \texttt{true} and not when it is \texttt{false}.

\subsection{Fixpoint}
\label{app:fix}

The fixpoint iterations manipulate \emph{state} and \emph{transition} kernels, of the following types:
\begin{rocq}
(*@\rocqat{pstate}@*)pstate R g r := R.-sfker mctx g ~> mctx (lifted r)
(*@\rocqat{ptrans}@*)ptrans R g r := R.-sfker pt ~> mctx (lifted r)
\end{rocq}
A state defines for each ambient environment $\gamma$ a measure over partial environments $\rho$.
A transition computes the next partial environment from a pair \mbox{\texttt{p : pt}} of a partial environment and an ambient environment (Section~\ref{app:env}).
The fixpoint is defined in the Rocq section \rocqsec{sec_letrec_semantics}{letrec\_semantics} \cite[file \rocqfile{analysis_stdlib/lang_syntax.v}{lang\_syntax.v}]{letrecdev}:
\begin{rocq}
(*@\rocqat{gsel}@*)Definition gsel i (x : @mctx R (r ++ g)) : bool :=
  if eqn_guard (eqs i) is Some c then bval (r ++ g) c x else true.
\end{rocq}
\begin{rocqnext}
(*@\rocqat{sel}@*)Definition sel i : pval R (r ++ g) (nth Unit (map snd r) i) :=
  ite (measurable_gsel i) (eqn_ker (eqs i) true) (eqn_ker (eqs i) false).
\end{rocqnext}
\begin{rocqnext}
(*@\rocqat{branch}@*)Definition branch i := kprecomp (measurable_env r g) (sel i).
\end{rocqnext}
\begin{rocqnext}
(*@\rocqat{run}@*)Definition run i : ptrans R g r :=
  letin' (branch i) (ret (measurable_updl' r i)).
\end{rocqnext}
The kernel \mbox{\texttt{sel i}} tests the value of the guard (\texttt{gsel}, always \texttt{true} for a plain equation) and runs the kernel of the selected branch.
The kernel \mbox{\texttt{branch i}} runs \mbox{\texttt{sel i}} in the environment \mbox{\texttt{env p}} of \mbox{\texttt{r ++ g}} (which drops the flags, see Section~\ref{app:env}): following Section~\ref{app:background}, \texttt{env} appears through its measurability proof, and \mbox{\texttt{kprecomp (measurable\_env r g) k}} is the kernel $p \mapsto k(\texttt{env}\ p)$.
The kernel \mbox{\texttt{run i}} fires equation \texttt{i}: it samples a value $v$ from the selected branch $e$ and sets $x_i$ to $v$ with \texttt{updl} (whose measurability proof is \texttt{measurable\_updl'}): it yields the measure $\int \plsem{e}_\eta(dv)\; \delta_{\rho + [x_i \mapsto v]}$ over partial environments where~$x_i$~is~\mbox{defined}.

A step fires equation \texttt{i} if it is ready and does not define any variable otherwise (\mbox{\texttt{ret measurable\_fst}} returns the partial environment \texttt{p.1} unchanged).
Compared to Figure~\ref{fig:semantics}, a step directly returns the extended partial environment ($\delta_{\rho + [x_i \mapsto v]}$ or $\delta_\rho$), and not the extensions of $\rho$ ($\delta_{[x_i \mapsto v]}$ or $\delta_{[\,]}$) that \textit{fix} then adds to $\eta$.

\begin{rocq}
(*@\rocqat{step}@*)Definition step i : ptrans R g r :=
  ite (measurable_ready i) (run i) (ret measurable_fst).
\end{rocq}
\begin{rocqnext}
(*@\rocqat{round}@*)Definition round (k : pstate R g r) :=
  foldl (fun k i => letin' k (step i)) k (iota 0 (size r)).
\end{rocqnext}
\begin{rocqnext}
(*@\rocqat{bottom}@*)Definition bottom : pstate R g r :=
  ret (measurable_cst point).
\end{rocqnext}
A round $\plsem{E}_\eta$ runs the steps of all the equations in sequence,\footnote{\mbox{\texttt{iota 0 (size r)}} is the list of positions \mbox{\texttt{0, ..., size r - 1}} of the block variables.} and the iteration starts from the empty partial environment $\rho = [\,]$, i.e., $\eta = \gamma \setminus \mathit{vars}(E)$, with the Dirac measure at \texttt{point}.
Compared to Figure~\ref{fig:semantics}, a round evaluates the ready equations one after the other instead of all at once ($\otimes$).
However, two ready equations commute (lemma \texttt{F\_comm} \cite[file \rocqfile{analysis_stdlib/letrec_semantics.v}{letrec\_semantics.v}]{letrecdev}) since neither reads the variable defined by the other: an \emph{irrelevance} lemma states that the semantics of an expression only depends on its free variables (lemma \texttt{exec\_agree} \cite[file \rocqfile{analysis_stdlib/letrec_semantics.v}{letrec\_semantics.v}]{letrecdev}), and Fubini's theorem can swap the two integrals.

\subsection{The semantics of a block}
\label{app:block}

The first line of Figure~\ref{fig:semantics} integrates the continuation over the final partial environments when all the variables of the block are defined (call-by-value).
In Rocq, the indicator $\mathbf{1}_{\mathit{vars}(E) \subseteq \mathit{dom}(\eta)}$ is the test \texttt{cready} \cite[file \rocqfile{analysis_stdlib/lang_syntax.v}{lang\_syntax.v}]{letrecdev}, and the null kernel \texttt{fail'} is used elsewhere:
\begin{rocq}
(*@\rocqat{cready}@*)Definition cready (p : pt) : bool := all (dflag r ^~ p.1) (iota 0 (size r)).
\end{rocq}
\begin{rocqnext}
(*@\rocqat{letrec_sem}@*)Definition letrec_sem : pval R g t :=
  letin' (iter (size r) round bottom)
    (ite measurable_cready (kprecomp (measurable_env r g) ke) fail').
\end{rocqnext}
Compared to Figure~\ref{fig:semantics}, instead of iterating until no equation is ready, we run \mbox{\texttt{size r}} rounds, which is enough since each round defines at least one more variable as long as an equation is ready (\texttt{iter\_round\_block\_state}).

The semantics of a block, \mbox{\texttt{execP (exp\_letrec es e)}}, is \texttt{letrec\_sem} applied to the semantics of the bodies and of the continuation \cite[file \rocqfile{analysis_stdlib/lang_syntax.v}{lang\_syntax.v}]{letrecdev}:
\begin{rocq}
(*@\rocqat{execP_letrec}@*)Lemma execP_letrec g r t
    (es : forall n, exp P (r ++ g) (nth Unit (map snd r) n))
    (e : exp P (r ++ g) t) :
  execP (exp_letrec es e) = letrec_sem (fun n => exec_eqn (es n)) (execP e).
\end{rocq}

\noindent
Here, \mbox{\texttt{es n}} is the body of the \texttt{n}-th equation,
and \texttt{e} is the continuation $k$ of type \texttt{t}.
Both can read the variables of the block and of the ambient context (\mbox{\texttt{r ++ g}}).
The conclusion plugs everything together: \texttt{letrec\_sem} receives the equations of the bodies (\texttt{exec\_eqn}, Section~\ref{app:ready}) as \texttt{eqs}, and the kernel of the continuation (\mbox{\texttt{execP e}}) as~\texttt{ke}.

\begin{example}
The cycle $x = y,\ y = x$ gives the null measure for all continuations, and, as claimed in Section~\ref{sec:motivation}, the Kleene iteration from the null kernel stays null for all bodies (lemmas \texttt{exec\_cyc} and \texttt{kleene\_zero}~\cite[file \rocqfile{analysis_stdlib/letrec_semantics.v}{letrec\_semantics.v}]{letrecdev}).
\end{example}

\subsection{Dynamic and static scheduling}
\label{app:theorems}

The main theorems are stated in the Rocq section \rocqsec{sec_block}{block} \cite[file \rocqfile{analysis_stdlib/letrec_semantics.v}{letrec\_semantics.v}]{letrecdev}, which declares the contexts \texttt{g} and \texttt{r} (Section~\ref{app:ready}), the type \texttt{t} of the block, the block (\texttt{es} and \texttt{e}, as in \texttt{execP\_letrec}) and the ambient environment \mbox{\texttt{s : mctx g}}, i.e., $\gamma$.
Kernels are compared on every measurable set \texttt{U}, i.e., as measures.

The values $\mathbf{v}$ of the guards are represented by \emph{valuations}, i.e., functions \texttt{val} of type \texttt{valuation} mapping boolean variables to values (\rocqi|string -> option bool|).
The list \mbox{\texttt{valuations (bools r g)}} enumerates the valuations of the boolean variables in scope (\mbox{\texttt{bools r g}}).
A valuation is total (\texttt{totval}) when it gives a value to all variables in scope.
Compared to Theorem~\ref{thm:dynamic}, which sums over the values of the guards, the formal statement sums over the values of all the boolean variables in scope.

An order $\sigma$ of the equations is a list \texttt{L} of positions.
The kernel \mbox{\texttt{chain L}} corresponds to the chain $\kwf{let}\ \sigma(E)$, which runs the equations in the order \texttt{L}, without testing if equations are ready.
On the partial environments where the guards have the values $\mathbf{v}$, \mbox{\texttt{chain L}} is the chain of the equations $E^{\mathbf{v}}$ defined in Theorem~\ref{thm:dynamic}.
\begin{rocq}
(*@\rocqat{F}@*)Let F k i : K := letin' k (run eqs i).
(*@\rocqat{chain}@*)Definition chain L : K := foldl F (bottom g r) L.
\end{rocq}
Here, \texttt{K} is the type \mbox{\texttt{pstate R g r}} of the states of the fixpoint iteration (Section~\ref{app:fix}).\footnote{Outside the Rocq section \rocqsec{sec_letrec_semantics}{letrec\_semantics}, its variables become explicit arguments, as in \mbox{\texttt{run eqs i}} and \mbox{\texttt{bottom g r}}}.

\medskip

The order \texttt{L} is a \emph{schedule} under \texttt{val} (\mbox{\texttt{schedule val L}}) when \texttt{L} is a valid order for the dependencies between equations when the guards are fixed by \texttt{val}.
The equation defining a guard must also appear before the corresponding conditional equations.
Theorem~\ref{thm:dynamic} takes a function \texttt{L} that gives an order \mbox{\texttt{L val}} for each valuation \texttt{val}, and assumes that \mbox{\texttt{L val}} is a schedule under every total valuation:
\begin{rocq}
(*@\rocqat{execP_letrec_sum}@*)Theorem execP_letrec_sum (L : valuation -> seq nat) U :
  measurable U ->
  (forall val, totval (bools r g) val -> schedule val (L val)) ->
  execP (exp_letrec es e) s U =
  \sum_(val <- valuations (bools r g) | totval (bools r g) val)
    letin' (letin' (chain (L val)) (observe val)) cont s U.
\end{rocq}
Here, \mbox{\texttt{L val}} is the schedule $\sigma^{\mathbf{v}}$, the left-hand side is $\plsem{\plletrec{E}{k}}_\gamma$, and each term of the sum is $\plsem{\kwf{let}\ \sigma^{\mathbf{v}}(E^{\mathbf{v}})\ \kwf{in}\ \kwf{observe}(\mathbf{b} = \mathbf{v}); k}_\gamma$.
The kernel \mbox{\texttt{observe val}} keeps the partial environments where the booleans have the values given by \texttt{val}, and gives the null measure elsewhere.
We say that these partial environments are \emph{consistent} with \texttt{val}.
The kernel \mbox{\texttt{observe val}} is defined with the combinators of Section~\ref{app:background}, and corresponds to $\kwf{observe}(\mathbf{b} = \mathbf{v})$, i.e., $\plscore{\plite{\mathbf{b} = \mathbf{v}}{1}{0}}$. The kernel \texttt{cont} is a shortcut for \mbox{\texttt{kprecomp (measurable\_env r g) (execP e)}}, which runs the continuation $k$ on the environment \mbox{\texttt{env p}} of \mbox{\texttt{r ++ g}}.

The proof is by induction on the rounds.
On the partial environments that are consistent with a valuation, an equation is ready when its free variables are defined regardless of their values.
After each round, these partial environments thus all have the same set of defined variables, which grows deterministically.
Each round adds the variables whose equations are ready (lemma \texttt{iter\_round\_decomp}).
Any order in which these variables can be added gives the same measure (lemma \texttt{sched\_agnostic} in the Rocq section \rocqsec{sec_flat_cpo_theory}{flat\_cpo\_theory}~\cite[file \rocqfile{analysis_stdlib/letrec_semantics.v}{letrec\_semantics.v}]{letrecdev}), using the commutation of two ready equations (\texttt{F\_comm}).
In addition, under a valuation, the iteration defines all the variables if and only if a schedule exists (lemma \texttt{letrec\_solutionP}).

\medskip

Corollary~\ref{cor:static} states that if one order \texttt{L} is a schedule under every valuation, the block is the plain chain:
\begin{rocq}
(*@\rocqat{execP_letrec_uniform}@*)Corollary execP_letrec_uniform L U : measurable U ->
  (forall val, schedule val L) ->
  execP (exp_letrec es e) s U = letin' (chain L) cont s U.
\end{rocq}
The proof applies Theorem~\ref{thm:dynamic} with the same order for every valuation, and recombines the sum, since every partial environment is consistent with exactly one valuation (lemma \texttt{observe\_partition}).

\begin{example}
The full game example \cite[file \rocqfile{analysis_stdlib/letrec_game.v}{letrec\_game.v}]{letrecdev} is the block \texttt{game\_es} of Section~\ref{app:syntax} with a continuation that observes that the players are close and returns $c$:
\begin{rocq}
(*@\rocqat{game_e}@*)Definition game_e : @exp R P (game_r ++ [::])%SEQ Bool :=
  [let "_" := Score (if (#{"a"} - #{"b"} <R {1}:R) &&
                        (#{"b"} - #{"a"} <R {1}:R)
                     then {1}:R else {0}:R) in
   return #{"c"}].
\end{rocq}
\begin{rocqnext}
(*@\rocqat{game}@*)Definition game : @exp R P [::] Bool := exp_letrec game_es game_e.
\end{rocqnext}
The only boolean is $c$, and \texttt{alice\_first} and \texttt{bob\_first} are the two total valuations, $c = \mathit{true}$ and $c = \mathit{false}$.
Applying Theorem~\ref{thm:dynamic} with the schedules $\sigma^{\mathit{true}} = c, a, b$ (positions \mbox{\texttt{0; 1; 2}}) and $\sigma^{\mathit{false}} = c, b, a$ (positions \mbox{\texttt{0; 2; 1}}) gives the first step of the example of Section~\ref{sec:semantics}, where \mbox{\texttt{game\_chain L val}} is the term of the sum for the order \texttt{L} and the valuation \texttt{val}:
\begin{rocq}
(*@\rocqat{execP_game}@*)Theorem execP_game U : measurable U ->
  execP game tt U =
  game_chain [:: 0; 1; 2]%N alice_first tt U +
  game_chain [:: 0; 2; 1]%N bob_first tt U.
\end{rocq}
Here, \texttt{tt} is the empty ambient environment of the closed program \texttt{game}.
The proof only checks that the two schedules are valid: under \texttt{alice\_first}, the equation of $a$ only depends on~$c$ (its selected branch is $\plsample{\plnormal{0}{1}}$), so $a$ can come before $b$, and symmetrically.
Computing the chains (lemmas \texttt{chain\_alice} and \texttt{chain\_bob}, with the substitutions of Section~\ref{sec:semantics}) gives the closed form, where $\Phi$ is the cumulative distribution function of $\mathcal{N}(0, 1)$, and the posterior of the program with \kwf{normalize}:
\begin{rocq}
(*@\rocqat{game_posterior}@*)Theorem game_posterior :
  projT1 (execD (exp_normalize game)) tt [set true] =
  ((Phi (-1) - Phi (-3)) / ((Phi (-1) - Phi (-3)) + (Phi 10 - Phi (-10))))%:E.
\end{rocq}
Here, \texttt{projT1} extracts the function computed by \texttt{execD}, and \texttt{\%:E} injects a real number into the extended reals.
Numerically, $\Phi(-1) - \Phi(-3) \approx 0.157$ and $\Phi(10) - \Phi(-10) \approx 1$, hence the posterior $\approx 0.136$ of Section~\ref{sec:semantics}.
\end{example}

\end{document}